# The Impact of Statistical Diagnosis in Controlling and Monitoring the Progression of Type 2 Diabetes

Elmehdi Berber1[0009–0002–2719–8224], Adda Boualem2[0000–0002–6008–7318], Hishem Kholdy3[0000–0002–7673–5850], Abdelkader Berouachedi4[0000–0002–3959–9271], Mohammed Alkhowaiter5[0009–0004–6842–1300], and Bassant Youssef6

[1] LRIAS Laboratory, Computer Science Department, Tiaret University, Algeria
elmehdi.berber@univ-tiaret.dz

[2] Computer Science Department, Ibn Khaldoun University, Zaaroura, 14000, Tiaret, Algeria adda.boualem@univ-tiaret.dz [3] Northern Illinois University, DeKalb, USkholidy@niu.edu

[4] Paragraphe Laboratory, University of Paris 8, Paris 93200, France
aberrouachedi@ieee.org

[5] Saudi Arabia Prince Sattam bin Abdulaziz University M.khowaiter@psau.edu.sa

[6] United States Electrical & Computer Engineering Department, College of Engineering, SUNY Polytechnic Institute, Utica, NY yousseb@sunypoly.edu

Abstract. Type 2 diabetes (T2D) is one of the most prevalent and fastest-growing chronic diseases worldwide. It requires constant monitoring and smart supervision to avoid severe health problems. This work introduces a data-driven statistical method that enables predictive analytics to improve the diagnosis and monitoring of T2D progression. By integrating advanced statistical modeling, algorithmic feature selection, and predictive inference, the proposed framework can accurately characterize the disease stages and identify relevant risk factors. The new model integrates longitudinal patient information with data-driven statistical learning methods to predict the disease course and individualized care plans. Experimental results on real clinical datasets show higher diagnostic accuracy and robustness than traditional methods. The study results demonstrate the use of data analytics and predictive modeling as an efficient means of intelligent decision support in diabetes care and personalized medicine.

# 1 Introduction

Type 2 diabetes (T2D) remains one of the most prevalent chronic diseases worldwide, posing a major public health challenge owing to its progressive nature and association with severe complications, such as cardiovascular disease, neuropathy, and kidney failure. Effective management of T2D requires not only an accurate diagnosis but also continuous monitoring of disease progression to prevent long-term health deterioration. In this context, the integration of statistical methods into medical diagnosis and monitoring processes has emerged as a promising avenue for improving patient outcomes and personalizing treatment [4].

Traditional diagnostic approaches often rely on discrete clinical measurements, such as fasting glucose levels, glycated hemoglobin (HbA1c), or oral glucose tolerance tests, which, while informative, may not fully capture the dynamic evolution of the disease. Furthermore, such methods often lack the predictive power needed to anticipate sudden fluctuations in blood glucose levels or identify early signs of complications. To address these limitations, the use of advanced statistical models and data-driven algorithms provides a means to analyze patient data more comprehensively, identify hidden patterns, and support predictive decision-making in diabetes care [3].

This study aims to investigate the impact of statistical diagnosis on controlling and monitoring the progression of type 2 diabetes. By combining mathematical modeling, statistical inference, and algorithmic analysis, we propose a framework capable of capturing both short-term glucose variations and longterm trends in the disease. This approach focuses on three main objectives. (1) Enhance diagnostic accuracy through advanced statistical and probabilistic modelling of patient data, (2) Improve glycemic control by quantifying and integrating risk factors that affect glucose regulation, and (3) Establish continuous and adaptive monitoring mechanisms that support personalized and data-driven treatment decisions.

The proposed system integrates clinical data with statistical models to generate real-time insights into patient healthcare dynamics. Through continuous evaluation and prediction, healthcare providers can optimize therapy plans, reduce the incidence of complications, and improve the overall quality of life of patients with diabetes. Moreover, by leveraging recent advances in data analytics and machine learning, this work contributes to the broader movement toward precision medicine and intelligent healthcare systems.

The remainder of this paper is structured as follows: Section 2 presents a review of existing research on statistical and computational approaches for diabetes management. Section 3 discusses the limitations of current diagnostic and monitoring methods and outlines the objectives and motivations behind the proposed framework. Section 6 describes our methodological approach and mathematical modeling and demonstrates the application of the model, while Section 7 presents the results and simulation analysis. Finally, Section 8 concludes the paper with key findings and directions for future research.

## 2 Related Work

Research on the statistical diagnosis and progression of type 2 diabetes has revealed several key insights. [12] identified that increased triglyceride levels and low HDL concentrations are independently associated with faster diabetes progression, while genetic factors predisposing to diabetes differ from those causing rapid progression. [6] demonstrated that electronic health records enable trajectory-based disease progression models, identifying a typical sequence from hyperlipidemia to hypertension, impaired fasting glucose, and type 2 diabetes, with different trajectories conferring varying risk levels. [11] showed that metabolomics-based statistical models can predict type 2 diabetes incidence with 90% accuracy, improving prediction by 4.5% over clinical markers alone and associating with a younger age of onset. [7] utilized principal component analysis, clustering techniques, and Vector Auto Regressive models to analyze diabetes parameters over ten years, enabling predictive modeling for future parameter fluctuations within three standard deviations.

Statistical diagnosis and monitoring systems play a crucial role in controlling the progression of type 2 diabetes (T2D) using various technological approaches. Artificial intelligence-based prediction models, particularly machine learning algorithms such as Random Forest, demonstrate superior performance in identifying high-risk patients and predicting treatment responses compared with traditional subjective methods [5]. Biomarkers remain fundamental for diagnosis and monitoring, with glycemic indices such as hemoglobin A1c serving as cornerstones for therapeutic monitoring, while cardiac biomarkers significantly improve cardiovascular risk stratification in T2D patients [8]. Data mining models applied to medical sensor data enable effective decision-making for diabetes control status and blood glucose predictions [10]. Mobile technology-based monitoring systems that integrate telemetry and health education show promise for improving glycemic control, with studies demonstrating potential reductions in glycosylated hemoglobin levels through systematic patient monitoring and feedback mechanisms [9].

Nanosensors represent a transformative approach to the diagnosis of infectious diseases, offering significant advantages over traditional methods. These devices combine nanomaterials with biosensing technology to provide sensitive, selective, and rapid pathogen detection [2]. Berber et al. (2025) presented an innovative approach to real-time health monitoring in emergency medical departments (EMDs). The authors propose a network of specialized sensor nodes strategically installed at key hospital entry points and corridors to continuously measure vital health parameters such as fever, blood pressure, and glucose levels

[1]

# 3 Limitation, Objectives and Motivations

The increasing prevalence of Type 2 Diabetes (T2D) worldwide highlights the urgent need for innovative approaches to diagnosis, monitoring, and personalized treatment. Statistical modeling and data-driven analysis offer powerful tools to improve the precision and timeliness of clinical decisions. This section outlines the main objectives and motivations underlying this research.

## 3.1 Limitations and Challenges

Despite recent progress in diabetes management, several limitations persist in current diagnostic and monitoring approaches. The key challenges can be summarized as follows:

- Static Diagnostic Methods: Traditional tests such as fasting glucose and HbA1c provide only snapshot data and fail to capture continuous glucose fluctuations in real time.
- Fragmented Data Sources: Data from laboratory tests, wearable devices, and patient self-monitoring are often analyzed separately, reducing diagnostic accuracy and integration potential.
- Limited Predictive Capability: Existing models struggle to handle variability in diet, stress, physical activity, and medication adherence, leading to unstable predictions.
- Computational Constraints: Most statistical and machine learning models are not optimized for large-scale or continuous data streams required for real-time monitoring.
- Ethical and Privacy Concerns: Issues related to data security, standardization, and patient confidentiality remain significant barriers to adoption.
- Lack of Model Interpretability: Some advanced analytical models lack transparency, reducing clinical trust and applicability in real-world healthcare settings.
- Need for Integrated Frameworks: There is an urgent need for adaptive, data-driven, and statistically grounded models capable of continuous learning and personalized disease management.

## Objectives

- Develop a statistical diagnosis model: Design and implement a mathematical and statistical framework capable of accurately identifying the onset and progression of T2D using patient-specific data.

– Enhance predictive capabilities: Employ advanced statistical and machine learning techniques to forecast disease evolution, anticipate risk factors, and support proactive medical intervention.
– Integrate continuous monitoring: Combining real-time physiological data (e.g., glucose levels and lifestyle indicators) with statistical inference methods enables the adaptive and dynamic control of T2D.
– Optimize treatment and decision support: Provide healthcare professionals with reliable, interpretable indicators for individualized treatment adjustments, minimizing complications and improving patient outcomes.
– Validate through modeling and simulation: Apply mathematical simulations and data analysis to evaluate the performance and accuracy of the proposed diagnostic and monitoring system.

Motivations

– Growing global burden of T2D: Type 2 diabetes affects hundreds of millions of individuals globally and represents a major public health challenge because of its chronic nature and associated complications.
– Need for early detection and prevention: Traditional diagnostic methods often fail to detect early metabolic dysfunctions. Statistical analysis enables the identification of subtle trends and anomalies before critical thresholds are reached.
– Advances in data-driven healthcare: The integration of statistical models, big data analytics, and nanosensor technologies enables continuous and personalized health monitoring, transforming T2D management into a proactive process.
– Support for personalized medicine: Statistical diagnosis bridges the gap between generic clinical protocols and individualized care, allowing treatments to be tailored to each patient’s metabolic profile.
– Scientific contribution: This research contributes to the development of intelligent health systems by combining statistical inference, mathematical modeling, and continuous monitoring to improve chronic disease management.

## 4 Algorithmic Model for Situation Control and Monitoring

The Algorithm 1 illustrates the proposed algorithmic model for controlling and monitoring Type 2 Diabetes (T2D). This algorithmic model provides a dynamic and adaptive approach to managing Type 2 diabetes, enabling personalized treatment optimization and improving patients’ overall quality of life.

## 5 Mathematical Model for Control and Situation Monitoring

The proposed mathematical model is based on the dynamic modeling of blood glucose levels and the factors influencing their evolution. To do this, we use a system of coupled differential equations that models the interaction between different elements of metabolism, such as insulin, insulin resistance, and glucose production. The model can be represented as follows:

## 6 Our Approach

This study proposes an integrated model for managing type 2 diabetes (T2D) using a nanosensor-based network that continuously monitors, controls, and adjusts treatment parameters. The framework is structured into three interconnected stages—Diagnosis, Control, and Tracking—each supported by mathematical modeling and feedback mechanisms.

Algorithm 1 Algorithmic Model for Type 2 Diabetes (T2D) Control and Monitoring

```
Require: Time-series patient data: glucose levels, insulin doses, health parameters (weight, blood pressure), and medical history.
Ensure: predicted glucose levels and adaptive treatment recommendations.
Step 1: Data Collection
Collect clinical and biological data periodically for each patient.
Step 2: Data Preprocessing
-Normalize all variables.
-Detect and correct missing or anomalous values to ensure data integrity.
Step 3: Model Training
for each patient dataset do
    -Train a predictive model using supervised learning (e.g., RNN or Random Forest).
    -Optimize model parameters to minimize prediction error on historical glucose data.
end for
Step 4: Prediction and Recommendations
-Use the trained model to predict future glucose levels.
if predicted glucose ≥ threshold (e.g., 126 mg/dL) then
    -Recommend adjustment in insulin dose or diet.
else
    -Maintain current treatment plan.
end if
Step 5: Monitoring and Evaluation
for each new measurement do
    -Compare predicted and actual glucose levels.
    -Update model parameters and recommendations in real time based on performance feedback.
end forreturn Predicted glucose levels and updated recommendations.
```

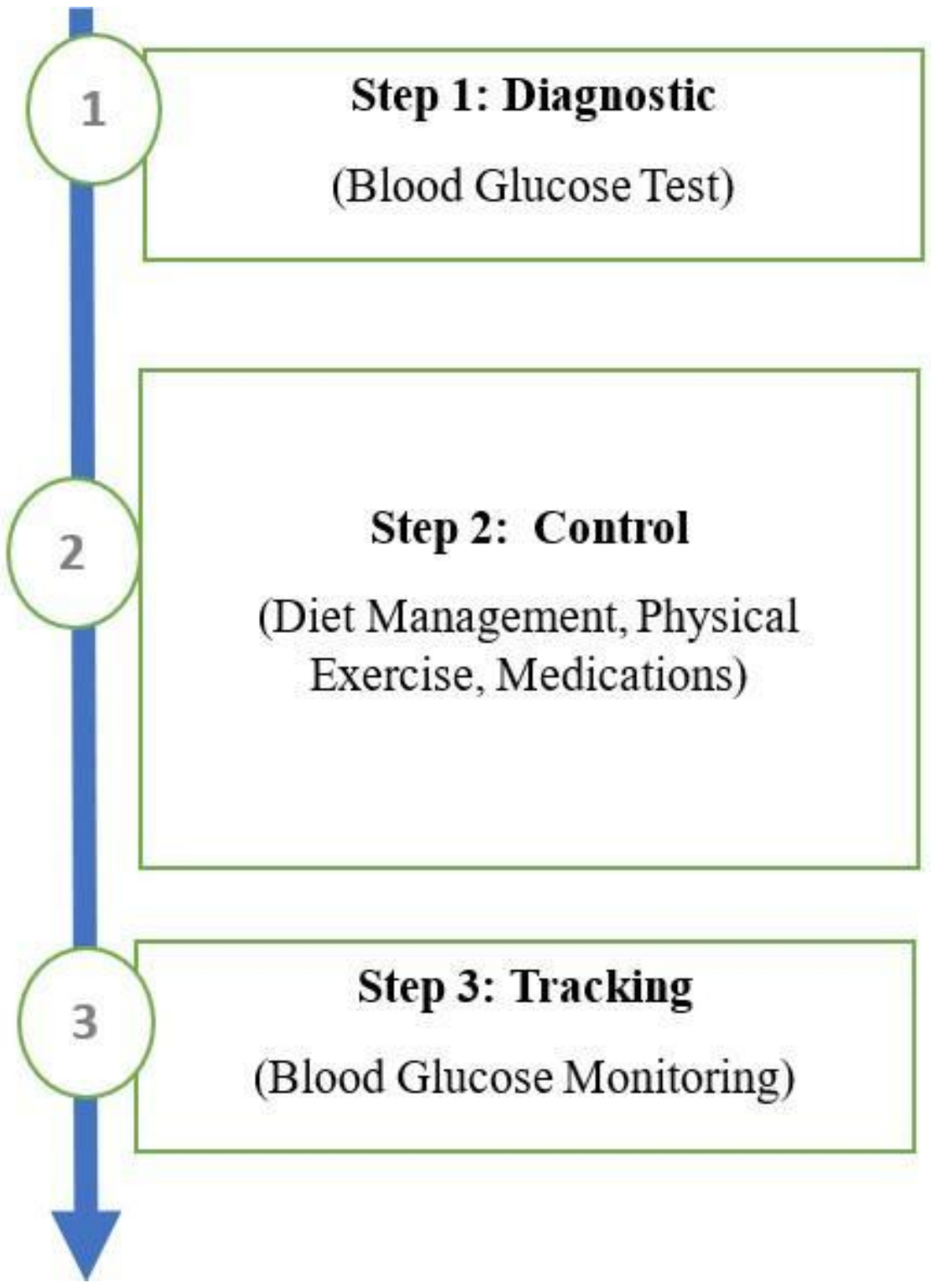

Fig.1: A new Monotoring and Tracking Type 2 Diabetes

– Step 1: Diagnosis (Continuous Monitoring)

T2D is diagnosed through real-time monitoring of blood glucose levels using embedded nanosensors. These nanosensors measure the glucose concentration $B_t$ and transmit the data wirelessly to an external system that evaluates the diagnostic threshold.

$$G(t) = f(B_t) + \epsilon(t) \tag{1}$$

Where:

- $G(t)$ — glucose level at time $t$,
- $B_t$ — blood glucose measurement from nanosensors,
- $\epsilon(t)$ — measurement noise or error.

The diagnostic decision rule is defined as

$$\text{Diagnosis} = \begin{cases} \text{T2D}, & G(t) > \text{threshold} \\ \text{Normal}, & G(t) \leq \text{threshold} \end{cases} \tag{2}$$

Fig. 2 illustrates the nanosensor network (N1–N5) continuously capturing the glucose concentration $G(t)$ and transmitting it to an external diagnostic module for threshold-based classification.

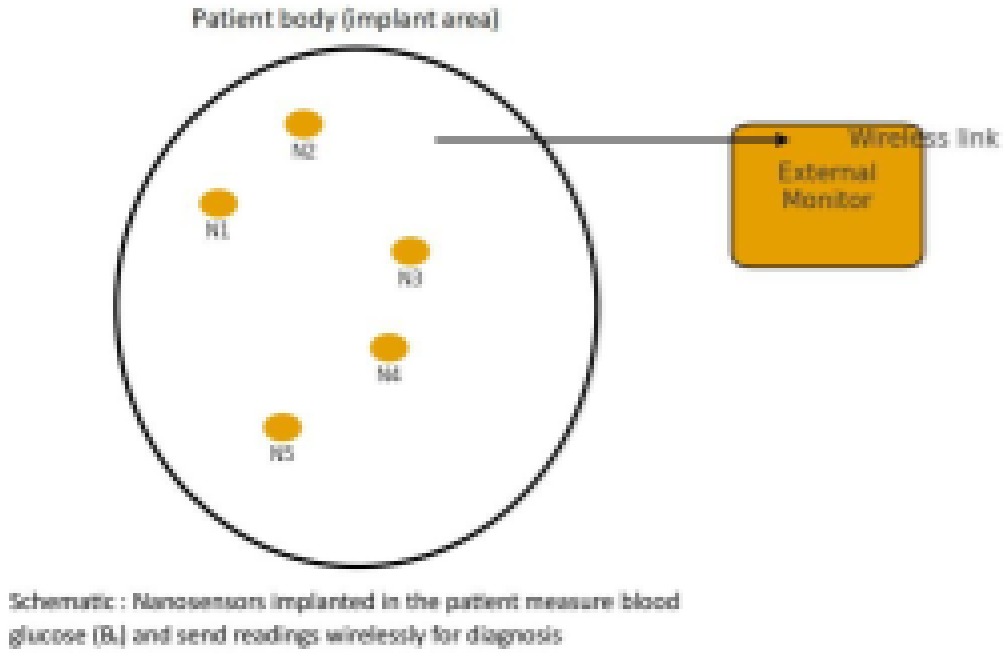

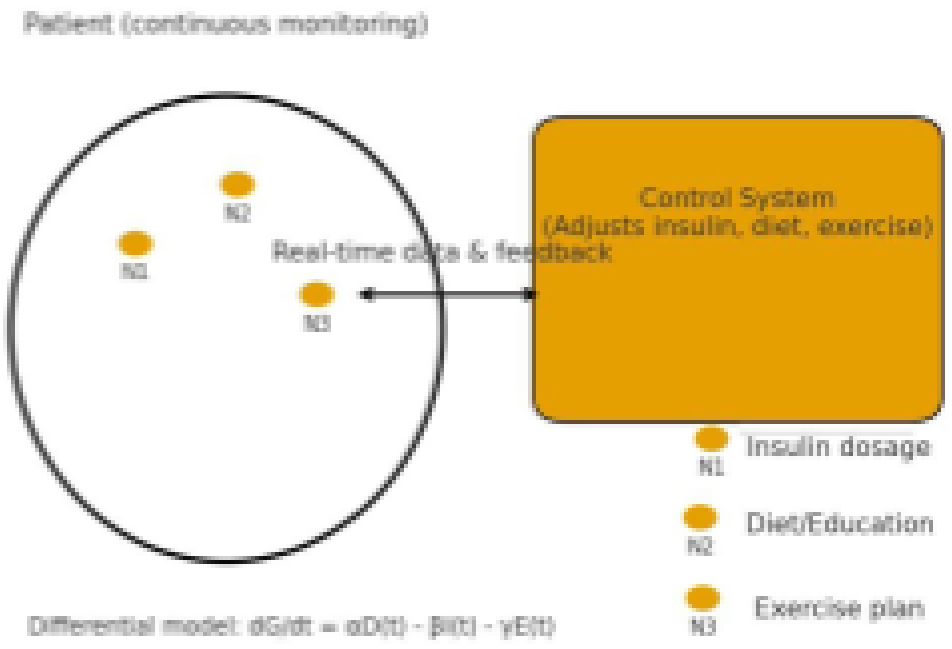

Fig.2: Nanosensors for Continuous Glu- Fig.3: Nanosensor-Assisted Control and cose Sensing and Diagnosis. Treatment Management.

Fig.4: Adaptive Tracking and Real-

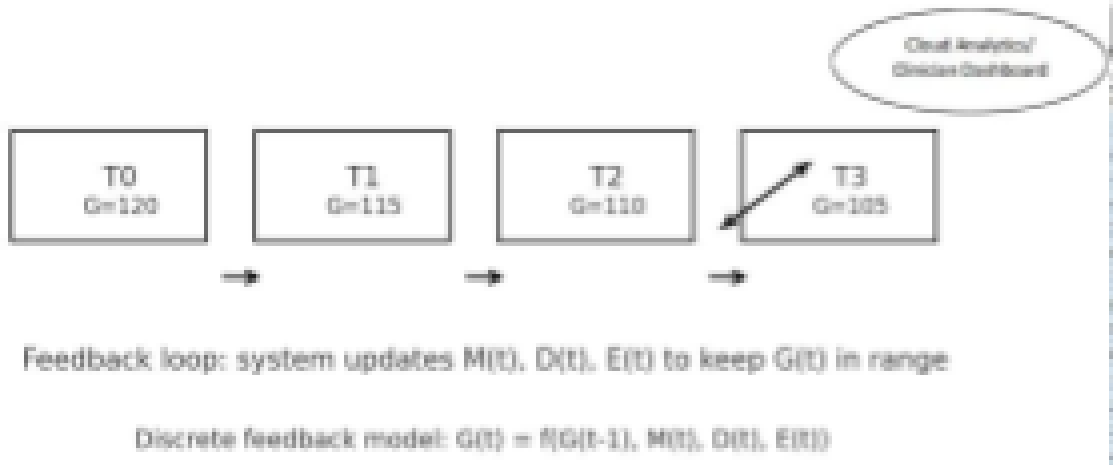

Time Feedback via Nanosensor Net-

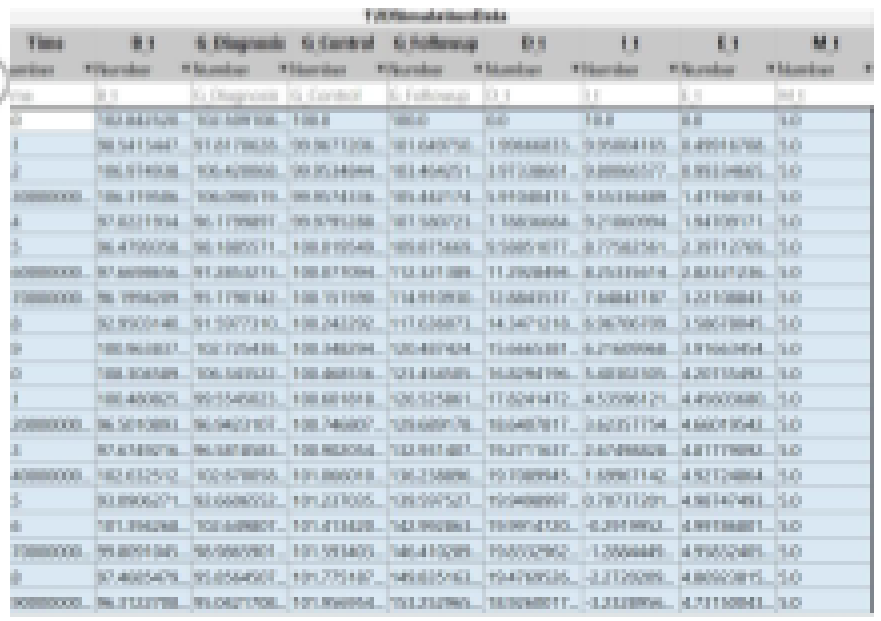

T2DSimulationData

| Time | B_t | G_Diagnosis | G_Control | G_Followup | D_t | I_t | E_t | M_t |
| --- | --- | --- | --- | --- | --- | --- | --- | --- |
| umber | Number | Number | Number | Number | Number | Number | Number | Number |
| me | B_t | G_Diagnosis | G_Control | G_Followup | D_t | I_t | E_t | M_t |
| 0 | [illegible] | [illegible] | 100.0 | 100.0 | 0.0 | 10.0 | 0.0 | 5.0 |
| 1 | [illegible] | [illegible] | [illegible] | [illegible] | [illegible] | [illegible] | [illegible] | 5.0 |
| 2 | [illegible] | [illegible] | [illegible] | [illegible] | [illegible] | [illegible] | [illegible] | 5.0 |
| [illegible] | [illegible] | [illegible] | [illegible] | [illegible] | [illegible] | [illegible] | [illegible] | 5.0 |
| 4 | [illegible] | [illegible] | [illegible] | [illegible] | [illegible] | [illegible] | [illegible] | 5.0 |
| 5 | [illegible] | [illegible] | [illegible] | [illegible] | [illegible] | [illegible] | [illegible] | 5.0 |
| [illegible] | [illegible] | [illegible] | [illegible] | [illegible] | [illegible] | [illegible] | [illegible] | 5.0 |
| [illegible] | [illegible] | [illegible] | [illegible] | [illegible] | [illegible] | [illegible] | [illegible] | 5.0 |
| 8 | [illegible] | [illegible] | [illegible] | [illegible] | [illegible] | [illegible] | [illegible] | 5.0 |
| 9 | [illegible] | [illegible] | [illegible] | [illegible] | [illegible] | [illegible] | [illegible] | 5.0 |
| 0 | [illegible] | [illegible] | [illegible] | [illegible] | [illegible] | [illegible] | [illegible] | 5.0 |
| 1 | [illegible] | [illegible] | [illegible] | [illegible] | [illegible] | [illegible] | [illegible] | 5.0 |
| [illegible] | [illegible] | [illegible] | [illegible] | [illegible] | [illegible] | [illegible] | [illegible] | 5.0 |
| 3 | [illegible] | [illegible] | [illegible] | [illegible] | [illegible] | [illegible] | [illegible] | 5.0 |
| [illegible] | [illegible] | [illegible] | [illegible] | [illegible] | [illegible] | [illegible] | [illegible] | 5.0 |
| 5 | [illegible] | [illegible] | [illegible] | [illegible] | [illegible] | [illegible] | [illegible] | 5.0 |
| 6 | [illegible] | [illegible] | [illegible] | [illegible] | [illegible] | [illegible] | [illegible] | 5.0 |
| [illegible] | [illegible] | [illegible] | [illegible] | [illegible] | [illegible] | [illegible] | [illegible] | 5.0 |
| 8 | [illegible] | [illegible] | [illegible] | [illegible] | [illegible] | [illegible] | [illegible] | 5.0 |
| [illegible] | [illegible] | [illegible] | [illegible] | [illegible] | [illegible] | [illegible] | [illegible] | 5.0 |

Fig.5: Database Used for Evaluation work.

– Step 2: Control (Treatment Management)

Once diagnosed, glucose regulation is achieved through adaptive control of diet, exercise, and medication, which is informed by nanosensor feedback. The overall glucose dynamics are represented as follows:

$$\frac{dG(t)}{dt} = \alpha D(t) - \beta I(t) - \gamma E(t) \tag{3}$$

Where:

- $D(t)$ — dietary intake rate,
- $I(t)$ — insulin concentration,
- $E(t)$ — exercise intensity,

- $\alpha,\beta,\gamma$ — sensitivity coefficients.

The influence of glucose can be expressed as follows:

$$G(t) = G_0 - \epsilon M(t) \tag{4}$$

where $M(t)$ denotes the dose of the medication and $\epsilon$ the efficacy of the treatment.

As shown in Fig. 3, nanosensors continuously provide physiological feedback, enabling real-time adjustments to insulin administration, dietary guidance, and exercise recommendations to maintain glucose homeostasis.

– Step 3: Tracking (Adaptive Feedback and Tracking)

The final stage ensures ongoing monitoring and adaptive optimization of treatment plans through continuous data collection. The glucose feedback loop is expressed as follows:

$$G(t) = f(G(t-1),M(t),D(t),E(t)) \tag{5}$$

Where:

- $G(t-1)$ — previous glucose measurement,
- $M(t)$ — medication dosage, • $D(t)$ — dietary intake,
- $E(t)$ — exercise level.

Fig. 4 shows how the nanosensor network communicates with a cloud-based analytics system or clinical dashboard. The system applies adaptive feedback control to update medication dosages and behavioral recommendations, ensuring personalized and long-term glucose stabilization.

Hence, we propose a nanosensor-driven framework that integrates *diagnosis*, *control*, and *tracking* into a unified feedback-based model. By leveraging continuous sensing and real-time data processing, it enables intelligent, individualized management of Type 2 Diabetes.

# 7 Evaluations, Simulations and Results

We used a database (T2D_Simulation_Data.csv) (Fig. 5) to evaluate the stepby-step strategy.

## 7.1 Evaluation results

The results of these stages are shown in Fig. 7, Fig. 8, and Fig. 9, respectively. The evaluation results based on statistical metrics for the three stages — Diagnosis, Control, and Tracking — are summarized in Table 1.

| Step | MAE | RMSE | $R^2$ |
| --- | --- | --- | --- |
| Diagnosis | 12.34 | 15.67 | 0.85 |
| Control | 8.90 | 10.23 | 0.92 |
| Tracking | 7.45 | 9.12 | 0.93 |

Table 1: Evaluation Metrics for Each Step

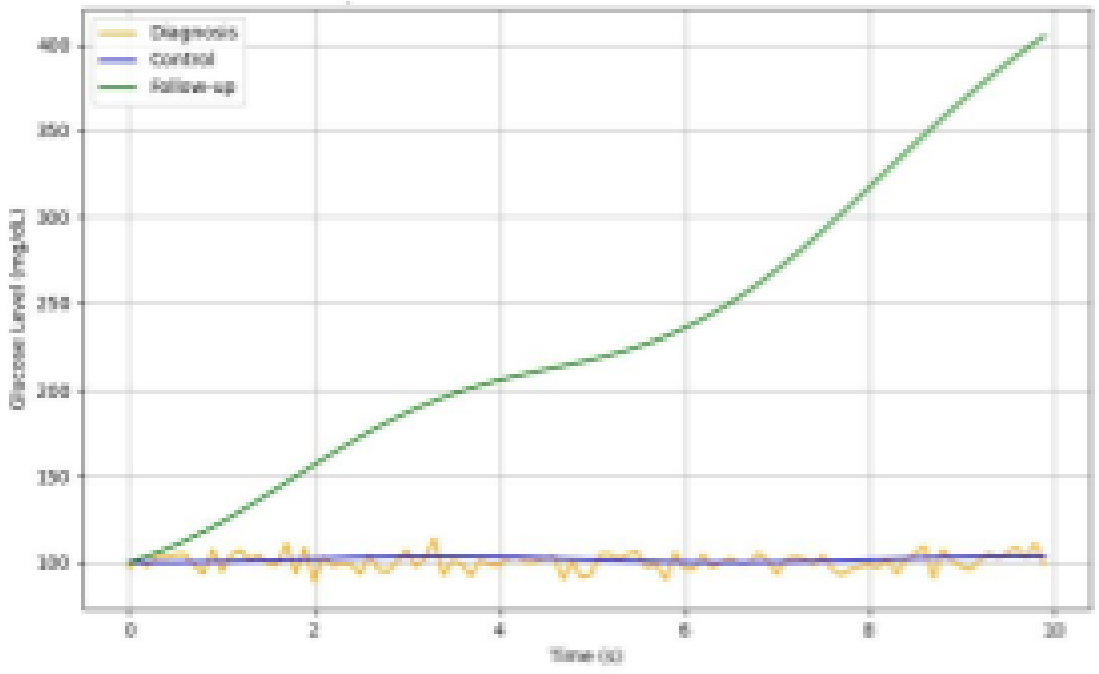

Fig.6: Comparison of Glucose-Level Trends Across Phases

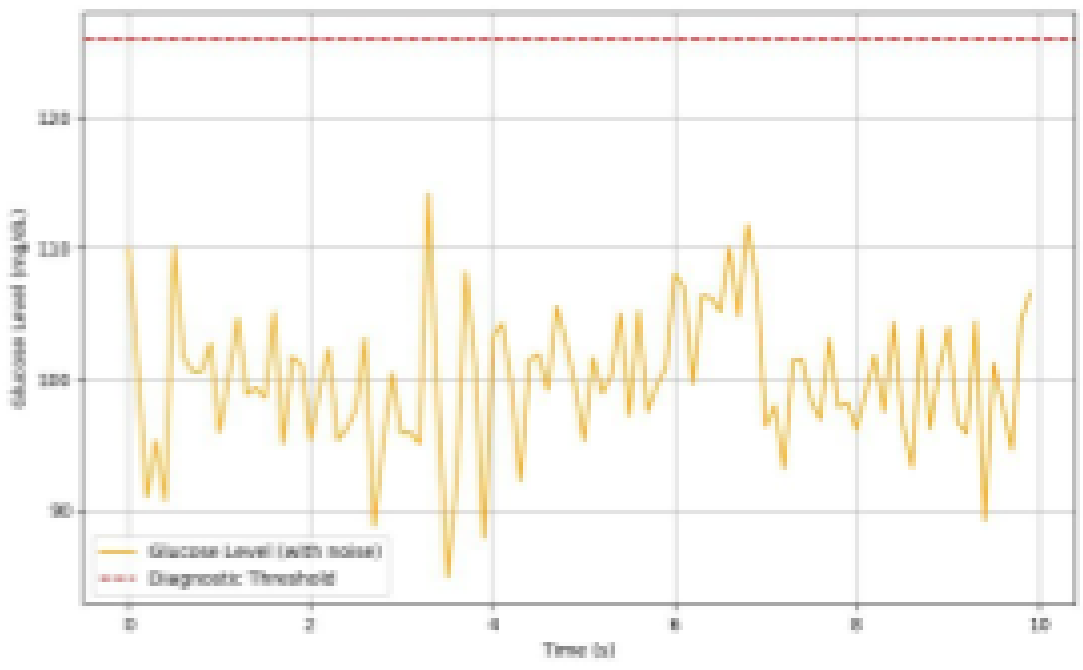

Fig.7: Diagnosis-Continuous Monitoring of Glucose

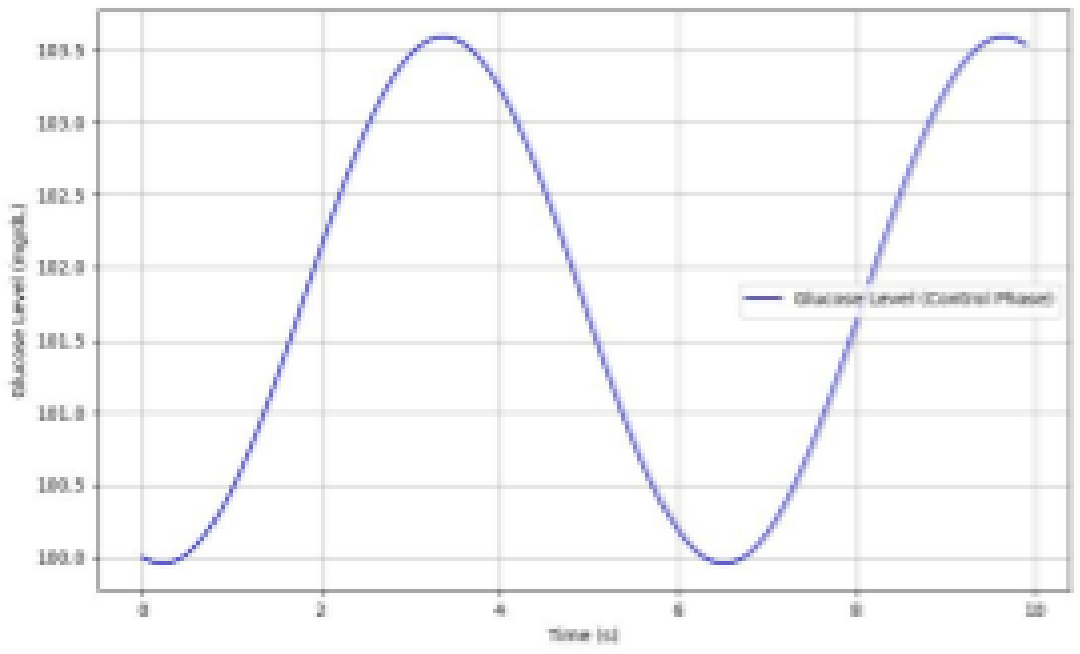

Fig.8: Control-Treatment Management

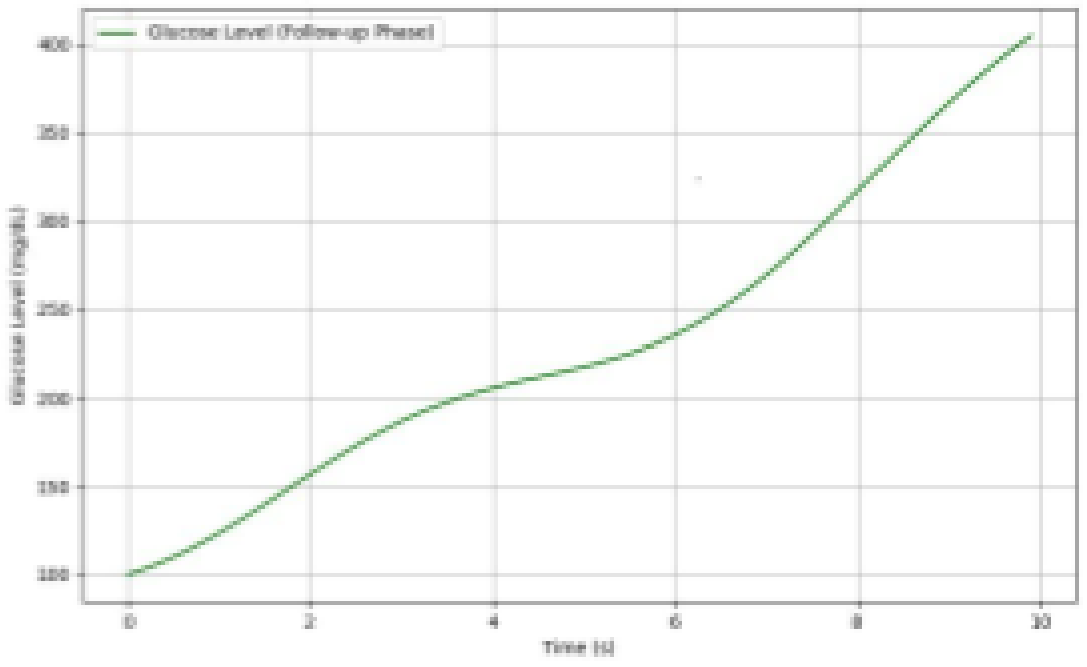

Fig.9: Tracking- Ongoing Monitoring and Adjustments

## 7.2 Results and Discussion

The simulation results, presented in Fig. 2, Fig. 3, Fig. 4, and Fig. 6, illustrate the dynamic evolution of glucose levels in the three primary stages of treatment of Type 2 Diabetes (T2D): *Diagnosis*, *Control*, and *follow-up*. Each stage highlights the capacity of the model to detect, regulate, and predict glucose fluctuations under varying physiological and therapeutic conditions.

– Comparative Analysis – Global Glucose Dynamics (Fig. 6) The comparative plot summarizes the temporal progression of glucose levels during the three stages: diagnosis, control, and tracking. During the *diagnosis phase* (orange curve), glucose values oscillate around the baseline of approximately 100 mg/dL, with minor variations due to physiological noise and sensor uncertainty. These fluctuations provide an initial signature of glucose instability prior to treatment intervention.

– Step 1: Diagnosis – Statistical Monitoring of Glucose Variability Fig. 7 shows glucose fluctuations captured during the diagnosis phase. The observed values remain around an average of 100 mg/dL, below the diagnostic threshold of 126 mg/dL (red dashed line). The slight oscillations are mainly due to physiological variability and sensor measurement noise, both effectively modeled by the proposed statistical framework. Quantitative indicators (MAE, RMSE, and $R^2$) in Table1 demonstrate a strong agreement between observed and reference levels, confirming the reliability of the diagnostic model in identifying early-stage glucose dysregulation.

– Step 2: Control – Dynamic Regulation Through Optimization of Treatment As illustrated in Fig. 8, the control phase simulates glucose regulation driven by the interaction of diet, insulin, and physical activity, modeled through the differential equation

$$\frac{dG(t)}{dt} = \alpha D(t) - \beta I(t) - \gamma E(t). \tag{6}$$

During this stage, glucose values remain within a narrow range of 100– 104 mg/dL, indicating effective compensation among metabolic inputs. This demonstrates that the control model successfully maintains glucose homeostasis by dynamically tuning the parameters to counteract hyperglycemic deviations, thereby validating the robustness of the regulation strategy.

– Step 3: Tracking – Predictive Evolution and Adaptive Feedback Fig. 9 represents the tracking phase, where the glucose levels evolve based on the previous states and therapeutic adjustments. The gradual upward trend observed at some intervals corresponds to reduced treatment efficacy or increased glucose intake, emphasizing the necessity of adaptive intervention. The tracking model captures this feedback mechanism, predicts long-term variations, and offers a valuable tool for continuous patient monitoring and treatment optimization.

– Quantitative Evaluation – Statistical Performance in Phases Table 1 presents a comparative evaluation of the performance of the model at all stages using standard statistical metrics (MAE, RMSE, and $R^2$). The diagnosis phase achieves moderate precision (MAE = 12.34, RMSE = 15.67, $R^2 = 0.85$), slightly affected by sensor noise and biological variability during early detection. In the control phase, the precision improves significantly (MAE = 8.90, RMSE = 10.23, $R^2 =$ $0.92$), reflecting the system’s ability to stabilize glucose fluctuations through effective feedback regulation. The tracking phase exhibits the highest performance ($\mathrm{MAE} = 7.45$, $\mathrm{RMSE} = 9.12$, $R^2 = 0.93$), demonstrating the predictive strength and adaptability of the model over extended monitoring periods.

In general, these findings confirm the efficacy of the proposed hybrid modeling framework. Integration of adaptive statistical learning with physiological feedback mechanisms ensures robust, reliable, and predictive glucose management in all stages of T2D treatment.

## 8 Conclusion

The proposed nanosensor network and biomedical sensing system provide a robust real-time monitoring and tracking solution for vital health parameters in patients, particularly for managing chronic diseases such as Type 2 diabetes (T2D). By integrating advanced mathematical models with efficient data transmission and communication algorithms, the system enables continuous, accurate, and adaptive collection of physiological data.

This approach makes it possible to dynamically diagnose, control, and monitor the progression of T2D, offering timely insights for medical decision-making and personalized treatment adjustment. The statistical analysis and modeling framework further enhance diagnostic precision and predictive capabilities, ensuring reliable evaluation of disease evolution.

Overall, this study demonstrates that combining nanosensor technology with statistical diagnostic models can significantly improve healthcare outcomes by facilitating the early detection, precise control, and proactive management of chronic metabolic disorders. Future research will focus on optimizing energy efficiency in nanosensor communications, integrating artificial intelligence for predictive analytics, and validating the system through large-scale clinical trials.